\documentclass[twocolumn,showpacs,preprintnumbers,prb]{revtex4}
\usepackage{amsmath}
\usepackage{graphicx}
\usepackage{epstopdf}
\usepackage{dcolumn}
\usepackage{bm}
\usepackage[colorlinks,citecolor=blue,linkcolor=red]{hyperref}
\usepackage{color}
\usepackage{comment}

\begin{document}

\title{Floquet-coherence-induced nonequilibrium energy transport in a driven spin-boson model with noncommuting bath couplings}
\author{Xiufeng Cao$^{1}$}
\email{xfcao@xmu.edu.cn}
\author{Chen Wang$^{2}$}
\email{wangchen@zjnu.cn}
\author{Dahai He$^{1}$}
\email{dhe@xmu.edu.cn}
\affiliation{$^{1}$Department of Physics, Xiamen University, Xiamen 361005, China\\
$^{2}$Department of Physics, Zhejiang Normal University, Jinhua 321004,
China }
\date{\today }

\begin{abstract}
We investigate nonequilibrium energy transport in a periodically driven spin-boson model with noncommuting system--bath couplings. The left reservoir couples through \(\sigma_x\) and induces three finite-frequency Floquet transition channels, while the driven transformation of the \(\sigma_z\)-coupled right reservoir generates both a finite-frequency transition channel and a longitudinal zero-frequency contribution, the latter providing a dominant source of the nonsecular modification of the steady-state energy currents. Combining a canonical transformation, Floquet theory, and full counting statistics, we derive the steady-state energy currents within nonsecular and secular master-equation treatments and analyze interference among multiple Floquet transition channels. For an Ohmic right bath, the zero-frequency symmetric-noise contribution $d_R=s_R(0)$ remains finite and tends to smooth the transport signatures of nonsecular interference. By introducing an infrared-suppressed Ohmic spectrum with $d_R=0$, we isolate finite-frequency nonsecular effects. Under weak driving, the left-bath current develops a split-peak structure near resonance, whereas the right-bath current exhibits additional local extrema and multiple current reversals. These features arise from finite-frequency nonsecular interference and population--coherence coupling. As the driving amplitude increases, the nonsecular structures are progressively suppressed and the nonsecular and secular currents converge. Our results clarify the distinct roles of zero-frequency bath noise and finite-frequency coherence in driven quantum energy transport.
\end{abstract}

\maketitle

\section{Introduction}

Quantum energy transport in periodically driven open systems provides a fundamental setting for exploring nonequilibrium quantum thermodynamics and for controlling energy exchange at the microscopic scale \cite{Mori2023Floquet,JuanDelgado2021FirstLaw}. Periodic driving dresses the system eigenstates and generates multiple Floquet transition channels through which energy can be exchanged with the environment \cite{Mori2023Floquet,Szczygielski2013Floquet}. Floquet--Redfield master-equation approaches provide a useful framework for resolving such drive-induced dissipative channels and have recently been extended to quantum transport under multiple periodic drives \cite{Qaleh2022Floquet,Mosallanejad2025FloquetRedfield}. As a consequence, the resulting transport can depend not only on the populations of the Floquet states but also on quantum coherences and interference between distinct dissipative pathways \cite{Qaleh2022Floquet}. In particular, when different Floquet--Bohr frequencies are not well separated compared with the relevant dissipative scales, cross-frequency terms neglected by the secular approximation may contribute appreciably to the stationary dynamics \cite{Mori2023Floquet,Qaleh2022Floquet}. Recent developments have sharpened this issue. A generalized Floquet-Redfield treatment of heat transport in a driven spin-boson model has shown that Markovian and full-secular reductions can substantially modify the predicted heat current outside their respective regimes of validity \cite{Magazzu2026GFR}. Complementary partially secularized and Floquet-Liouville approaches have further demonstrated that steady-state coherences and cross-frequency couplings can be essential for thermodynamic consistency and can hybridize quasienergy-resolved dissipative channels into collective modes \cite{Tude2026PartialSecularization,Akbari2026FloquetGME}. These results highlight the need to identify the microscopic origin of nonsecular transport signatures in concrete multibath settings.

The nonequilibrium spin-boson model provides a paradigmatic platform for addressing these questions because it combines a minimal quantum system with controllable system--bath interactions and thermal biases \cite{Boudjada2014SpinBoson,jcpqua}. Qualitatively new transport behavior can emerge when distinct baths couple to the system through noncommuting operators \cite{Duan2020Noncommutative,Zhang2024ThermalChoke,Brenes2025Noncommuting}. Recent reaction-coordinate and effective-Hamiltonian studies have extended this picture beyond second order and into the strong-coupling regime, showing that noncommuting bath operators can generate higher-order interbath transport pathways and cooperative bath effects that are absent in additive weak-coupling descriptions \cite{AntoSztrikacs2022ThermalTransport,Garwola2024Noncommuting}. In particular, transverse and longitudinal couplings act on different components of the two-level system and generate distinct dissipative channels, allowing population dynamics and quantum coherence to become intertwined. In a given energy or Floquet basis, the energy current can accordingly be decomposed into contributions associated with the diagonal populations and the off-diagonal coherences of the reduced density matrix \cite{prb108dricoh}. The coherence-associated contribution provides a direct characterization of how stationary quantum coherence enters the transport process, while coherence may also influence the current indirectly through its coupling to the populations. Periodic driving further enriches this structure by generating multiple Floquet sidebands and enabling interference among frequency-resolved dissipative channels \cite{Szczygielski2013Floquet,Qaleh2022Floquet}. A recent analysis of the driven spin-boson model has further related steady-state coherence to the spectral overlap between neighboring Floquet quasifrequencies and demonstrated its strong dependence on the orientation of the system-bath coupling \cite{Cao2026SteadyCoherence}. This observation suggests that transverse and longitudinal reservoirs may influence coherence-sensitive transport through qualitatively different frequency sectors. These considerations make a nonsecular treatment particularly relevant for identifying coherence-sensitive features that are discarded when population and coherence sectors are decoupled by the secular approximation.

Against this background, we investigate steady-state energy transport in a periodically driven spin-boson model in which the left and right baths couple through the noncommuting operators $\sigma_x$ and $\sigma_z$, respectively. The central objective is not merely to compare nonsecular and secular predictions, but to identify the bath-frequency sectors responsible for their difference. In contrast to existing single-bath or generic Floquet analyses, the present two-bath setting allows us to disentangle the zero-frequency symmetric noise generated by the longitudinal coupling channel from finite-frequency interference among distinct Floquet transitions. We combine a canonical-transformation treatment beyond the conventional rotating-wave approximation \cite{prb110cohdes}, Floquet theory \cite{Mori2023Floquet,Szczygielski2013Floquet}, and full counting statistics \cite{Esposito2009FCS,Harbola2007Counting,Esposito2006QME} to derive the steady-state energy currents within both nonsecular and secular master-equation treatments. We show that the finite zero-frequency contribution $d_R=s_R(0)$ of an Ohmic right bath tends to smooth the signatures of nonsecular interference. By introducing an infrared-suppressed Ohmic spectrum with $d_R=0$ while preserving the finite-frequency response, we expose the underlying finite-frequency nonsecular effects. In the weak-driving regime, the nonsecular left-bath current develops a split-peak structure near resonance, whereas the right-bath current exhibits additional local extrema and multiple current reversals that are absent in the secular treatment. As the driving amplitude increases, these nonsecular structures are progressively suppressed and the nonsecular and secular currents converge. We further examine the influence of thermal bias, thereby clarifying the distinct roles of zero-frequency bath noise, Floquet coherence, and driving strength in nonequilibrium quantum energy transport.

\section{Model and Theory}
\label{model}
\subsection{Model}
\begin{figure}[tbh]
\includegraphics[width=1.0\columnwidth]{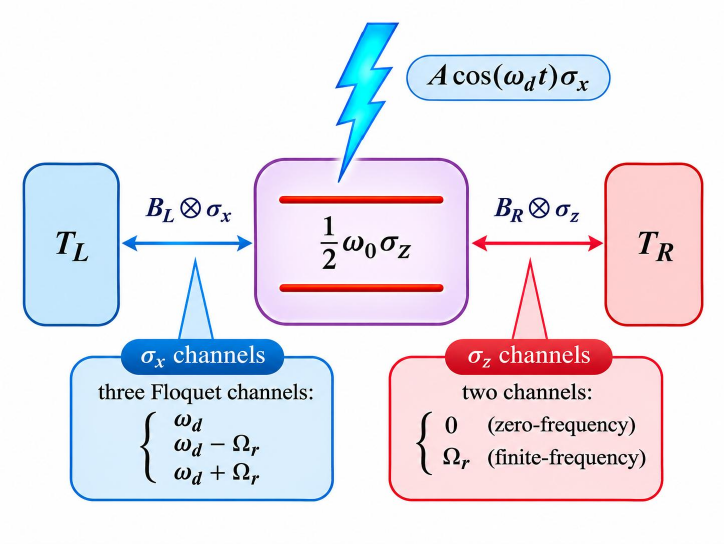}
	\caption{(Color online)
Schematic of the periodically driven spin-boson model with noncommuting bath couplings. The two-level system is driven by $A\cos(\omega_d t)\sigma_x$ and coupled to the left and right bosonic baths through $\sigma_x$ and $\sigma_z$, respectively. The transverse left-bath coupling gives rise to three finite-frequency Floquet--Bohr channels, $\omega_d$, $\omega_d-\Omega_r$, and $\omega_d+\Omega_r$, whereas the longitudinal right-bath coupling contains a zero-frequency channel and a finite-frequency channel at $\Omega_r$.
}
\label{Fig1}
\end{figure}

The nonequilibrium driven spin-boson model with noncommuting bath couplings consists of a periodically driven two-level system coupled to two independent bosonic baths maintained at generally different temperatures, as illustrated in Fig.~\ref{Fig1}. The two-level system $\frac{\omega_0}{2}\sigma_z$ is driven by $A\cos(\omega_d t)\sigma_x$. The left and right baths couple to the spin through the noncommuting operators $\sigma_x$ and $\sigma_z$, respectively. Setting $\hbar=k_B=1$, we introduce the collective bath operators $\hat B_\nu=\sum_k g_{k,\nu}
\left(a_{k,\nu}^{\dagger}+a_{k,\nu}\right),$ with $\nu\in\{L,R\}.$
Then the total Hamiltonian is
\begin{equation}
H(t)=H_S(t)+H_B+H_I,
\label{eq:total-hamiltonian}
\end{equation}
where
\begin{align}
H_S(t)
&=\frac{\omega_0}{2}\sigma_z
+A\cos(\omega_dt)\sigma_x,
\label{eq:system-hamiltonian}\\
H_B
&=\sum_{k,\nu}\omega_{k,\nu}
a_{k,\nu}^{\dagger}a_{k,\nu},
\label{eq:bath-hamiltonian}\\
H_I
&=\hat B_L\otimes\sigma_x
+\hat B_R\otimes\sigma_z.
\label{eq:interaction-hamiltonian}
\end{align}
Here, $a_{k,\nu}^{\dagger}$ ($a_{k,\nu}$) creates (annihilates) a boson of frequency $\omega_{k,\nu}$ in bath $\nu$, and $g_{k,\nu}$ denotes the corresponding system-bath coupling strength. The tensor-product symbols will be omitted hereafter for notational simplicity.

As a reference, we first consider the conventional rotating-wave approximation (RWA) applied to the time-dependent driving term \cite{Szczygielski2013Floquet,cr4}. Neglecting the counter-rotating components gives $A\cos(\omega_d t)\sigma_x
\simeq
\frac{A}{2}
\left(
e^{i\omega_d t}\sigma_-
+
e^{-i\omega_d t}\sigma_+
\right),$
where $\sigma_\pm=(\sigma_x\pm i\sigma_y)/2$. The system--bath interaction is kept unchanged, so that
\begin{equation}
\begin{aligned}
H_{\mathrm{RWA}}(t)
={}&
\frac{\omega_0}{2}\sigma_z
+\frac{A}{2}
\left(
e^{i\omega_d t}\sigma_-
+e^{-i\omega_d t}\sigma_+
\right) \\
&+H_B+\hat B_L\sigma_x+\hat B_R\sigma_z .
\end{aligned}
\label{eq:rwa-hamiltonian}
\end{equation}
In the rotating-frame transformation with $R(t)=\exp\left(i\frac{\omega_d t}{2}\sigma_z\right),$
we obtain
\begin{equation}
\begin{aligned}
\widetilde H_{\mathrm{RWA}}(t)
={}&
\frac{\Delta}{2}\sigma_z
+\frac{A}{2}\sigma_x
+H_B \\
&+\hat B_L
\left(
e^{-i\omega_d t}\sigma_-
+e^{i\omega_d t}\sigma_+
\right)
+\hat B_R\sigma_z ,
\end{aligned}
\label{eq:rwa-rotating-hamiltonian}
\end{equation}
where $\Delta=\omega_0-\omega_d$.

The conventional RWA is reliable near resonance in the weak-driving regime, where the counter-rotating terms remain perturbative. As the driving amplitude increases, however, these terms can substantially modify the dynamics and generate effects such as the Bloch--Siegert shift \cite{cr4,cr5,cr6}. A beyond-RWA treatment is therefore required once the driving is no longer weak.

To incorporate the leading counter-rotating effects, we employ a time-dependent unitary transformation of the type developed for strongly driven two-level systems beyond the conventional RWA \cite{cr1,cr11,cr4,cr5}. The transformed Hamiltonian is defined as
\begin{equation}
H'(t)
=
e^{S(t)}H(t)e^{-S(t)}
+i\left[\partial_t e^{S(t)}\right]e^{-S(t)},
\label{eq:unitary-transformed-hamiltonian}
\end{equation}
with
\begin{equation}
S(t)
=
i\frac{A\xi}{\omega_d}
\sin(\omega_d t)\sigma_x,
\end{equation}
where $\xi$ is a dimensionless parameter determined self-consistently. The detailed derivation of the resulting beyond-RWA Hamiltonian is given in Appendix~\ref{app:nrwa-transformation}.
The resulting effective Hamiltonian in the transformed frame can be written as
\begin{equation}
H'(t)=H'_S(t)+H_B+H'_I(t),
\label{eq:nrwa-effective-hamiltonian}
\end{equation}
where the effective system Hamiltonian is
\begin{equation}
H'_S(t)
=
\frac{\omega_0J_0(\zeta)}{2}\sigma_z
+
\frac{\widetilde A}{2}
\left(
e^{i\omega_dt}\sigma_-
+
e^{-i\omega_dt}\sigma_+
\right),
\label{eq:nrwa-system-hamiltonian}
\end{equation}
and the transformed system--bath interaction is
\begin{equation}
\begin{aligned}
H'_I(t)
={}&
\hat B_L\sigma_x
+
\hat B_R
\left[
J_0(\zeta)\sigma_z
\right.\\
&\left.
+2J_1(\zeta)\sin(\omega_dt)\sigma_y
\right].
\end{aligned}
\label{eq:nrwa-interaction-hamiltonian}
\end{equation}
Here, $\zeta=2A\xi/\omega_d$, and $\omega_0J_1(\zeta)=\widetilde A/2$ defines the renormalized driving amplitude. Apart from the renormalization of the effective parameters by the counter-rotating terms, the transformed Hamiltonian retains the same structure as that obtained within the RWA.

After applying the rotating-frame transformation, the total Hamiltonian can be written as
\begin{equation}
\widetilde H(t)
=
\widetilde H_S
+
H_B
+
\widetilde H_I(t),
\label{eq:rotating-frame-total-hamiltonian}
\end{equation}
where the effective system Hamiltonian is time independent,
\begin{equation}
\widetilde H_S
=
\frac{1}{2}
\left(
\widetilde\Delta\,\sigma_z
+
\widetilde A\,\sigma_x
\right).
\label{eq:rotating-frame-system-hamiltonian}
\end{equation}
Here, $\widetilde\Delta
=
\omega_0J_0(\zeta)-\omega_d$ and $\Omega_r
=
\sqrt{\widetilde\Delta^2+\widetilde A^2},$
are the renormalized detuning and the dressed-state splitting, respectively.

For the right-bath coupling, the transformation to the rotating frame generates a static contribution together with terms oscillating at 
\(2\omega_d\), with $R(t)
\left[
J_0(\zeta)\sigma_z
+
2J_1(\zeta)\sin(\omega_dt)\sigma_y
\right]
R^\dagger(t)
=
J_0(\zeta)\sigma_z
+
J_1(\zeta)\sigma_x
+ J_1(\zeta)\left[
\sin(2\omega_d t)\sigma_y
- \cos(2\omega_d t)\sigma_x
\right]$. Consistent with the single-photon approximation adopted in the transformed Hamiltonian, the rapidly oscillating terms at \(2\omega_d\) are neglected, yielding the effective coupling operator
\begin{equation}
S_R
=
J_0(\zeta)\sigma_z
+
J_1(\zeta)\sigma_x .
\label{eq:right-bath-effective-coupling}
\end{equation}
And the effective interaction Hamiltonian is
\begin{equation}
\widetilde H_I(t)
=
\hat B_L
\left(
e^{-i\omega_dt}\sigma_-
+e^{i\omega_dt}\sigma_+
\right)
+\hat B_RS_R.
\label{eq:corrected-effective-interaction}
\end{equation}
Although \(\widetilde H_S\) is time independent, the periodicity of the original driven problem is retained by the transformed system coupling operators.

We introduce the eigenstates of \(\widetilde H_S\) according to $\widetilde H_S|\phi_\alpha\rangle
=
\varepsilon_\alpha|\phi_\alpha\rangle,$ with $\alpha\in\{e,g\}.$
Defining $\tau_z
=
|\phi_e\rangle\langle\phi_e|
-
|\phi_g\rangle\langle\phi_g|,$ 
$\tau_+
=
|\phi_e\rangle\langle\phi_g|$ and $\tau_-
=
|\phi_g\rangle\langle\phi_e|,$
the effective system Hamiltonian becomes
\begin{equation}
\widetilde H_S
=
\frac{\Omega_r}{2}\tau_z.
\label{eq:diagonal-rotating-frame-hamiltonian}
\end{equation}
Within the rotating-frame Floquet gauge, the corresponding quasienergies is chosen as $\varepsilon_e=\frac{\Omega_r}{2}$ and $\varepsilon_g=-\frac{\Omega_r}{2},$
with quasienergy difference $\Omega_r=\varepsilon_e-\varepsilon_g$.
The Floquet--Fourier matrix elements is obtained directly from the periodic transformed coupling operators:
\begin{equation}
S_{\mu,\alpha\beta}^{(m)}
=
\frac{1}{T}
\int_0^Tdt\,
e^{-im\omega_dt}
\langle\phi_\alpha|
\widetilde S_\mu(t)
|\phi_\beta\rangle,
\qquad
T=\frac{2\pi}{\omega_d}.
\label{eq:rotating-frame-floquet-fourier-components}
\end{equation}
Equivalently, writing
\begin{equation}
\widetilde S_\mu(t)
=
\sum_m
\widetilde S_\mu^{(m)}e^{im\omega_dt},
\label{eq:rotating-frame-fourier-expansion}
\end{equation}
one has $S_{\mu,\alpha\beta}^{(m)}
=
\langle\phi_\alpha|
\widetilde S_\mu^{(m)}
|\phi_\beta\rangle.$

For the left bath, the transformed coupling operator is
\begin{align}
\widetilde S_L(t)
={}&
W_1
\left(
e^{i\omega_dt}
+
e^{-i\omega_dt}
\right)\tau_z
\nonumber\\
&+
\left(
W_3e^{i\omega_dt}
+
W_2e^{-i\omega_dt}
\right)\tau_+
\nonumber\\
&+
\left(
W_2e^{i\omega_dt}
+
W_3e^{-i\omega_dt}
\right)\tau_-,
\label{eq:left-rotating-frame-coupling}
\end{align}
where
\begin{equation}
W_1
=
\frac{\widetilde A}{2\Omega_r},
\qquad
W_2
=
\frac{\widetilde\Delta-\Omega_r}{2\Omega_r},
\qquad
W_3
=
\frac{\widetilde\Delta+\Omega_r}{2\Omega_r}.
\label{eq:left-coupling-coefficients}
\end{equation}
Thus the left-bath coupling contains only the harmonics \(m=\pm1\).

For the right bath, the resulting coupling operator is
\begin{equation}
\widetilde S_R(t)
=
C_z\tau_z
+
C_x(\tau_++\tau_-),
\label{eq:right-rotating-frame-coupling}
\end{equation}
where $C_z
=
\frac{
J_0(\zeta)\widetilde\Delta
+
J_1(\zeta)\widetilde A
}{\Omega_r}$ and $C_x
=
\frac{
-J_0(\zeta)\widetilde A
+
J_1(\zeta)\widetilde\Delta
}{\Omega_r}.$
The right-bath coupling contains only the zeroth Fourier harmonic.

In the Born--Markov--Redfield equation, the interaction-picture coupling operators are
\begin{equation}
\widetilde S_{\mu,I}(t)
=
e^{i\widetilde H_St}
\widetilde S_\mu(t)
e^{-i\widetilde H_St}.
\label{eq:system-interaction-picture-coupling}
\end{equation}
For the left bath, the complete interaction-picture coupling operator is
\begin{align}
\widetilde S_{L,I}(t)
={}&
W_1
\left(
e^{i\omega_dt}
+
e^{-i\omega_dt}
\right)\tau_z
\nonumber\\
&+
\left[
W_3e^{i(\omega_d+\Omega_r)t}
+
W_2e^{-i(\omega_d-\Omega_r)t}
\right]\tau_+
\nonumber\\
&+
\left[
W_2e^{i(\omega_d-\Omega_r)t}
+
W_3e^{-i(\omega_d+\Omega_r)t}
\right]\tau_-.
\label{eq:left-interaction-picture-coupling}
\end{align}
The corresponding positive Floquet--Bohr frequencies are
\begin{equation}
\omega_1=\omega_d,
\qquad
\omega_2=\omega_d-\Omega_r,
\qquad
\omega_3=\omega_d+\Omega_r.
\label{eq:left-positive-floquet-bohr-frequencies}
\end{equation}
They form a characteristic triplet structure analogous to the Mollow triplet of a strongly driven two-level system \cite{mollow}.

For the right bath, Eq.~\eqref{eq:right-rotating-frame-coupling} gives
\begin{equation}
\widetilde S_{R,I}(t)
=
C_z\tau_z
+
C_xe^{i\Omega_rt}\tau_+
+
C_xe^{-i\Omega_rt}\tau_-.
\label{eq:right-interaction-picture-coupling}
\end{equation}
Hence, although \(\widetilde S_R(t)\) contains only the Fourier harmonic \(m=0\), it couples to the Floquet--Bohr frequencies
\begin{equation}
0,
\qquad
+\Omega_r,
\qquad
-\Omega_r.
\label{eq:right-floquet-bohr-frequencies}
\end{equation}
The diagonal component $C_z\tau_z$ corresponds to zero-frequency Floquet component, whereas the off-diagonal component $C_x\tau_x$ induces transitions at the single nonzero Floquet--Bohr frequency
$\omega_4=\Omega_r$.

\subsection{Counting-Field-Dependent Master Equation and Energy Currents}

To evaluate the steady-state energy currents exchanged with the two baths, we employ the full-counting-statistics formalism and introduce the counting fields
$\boldsymbol{\chi}=(\chi_L,\chi_R)$. Starting from the Floquet-frame Hamiltonian obtained above, the counting-field-dependent Hamiltonian is defined as
\begin{equation}
H_{\boldsymbol{\chi}}^{F}(t)
=
e^{\frac{i}{2}\sum_{\nu}\chi_\nu H_{B,\nu}}
H^{F}(t)
e^{-\frac{i}{2}\sum_{\nu}\chi_\nu H_{B,\nu}}.
\label{eq:fcs-transformation}
\end{equation}
Since the counting transformation acts only on the bath degrees of freedom,
\begin{equation}
H_{\boldsymbol{\chi}}^{F}(t)
=
H_S^{F}
+
H_B
+
\hat B_L(\chi_L)S_L^{F}(t)
+
\hat B_R(\chi_R)S_R^{F},
\label{eq:fcs-hamiltonian}
\end{equation}
where
\begin{equation}
\hat B_\nu(\chi_\nu)
=
\sum_k g_{k,\nu}
\left[
a_{k,\nu}^{\dagger}
e^{i\chi_\nu\omega_{k,\nu}/2}
+
a_{k,\nu}
e^{-i\chi_\nu\omega_{k,\nu}/2}
\right].
\label{eq:fcs-bath-operator}
\end{equation}
At $\boldsymbol{\chi}=\boldsymbol{0}$, the counting fields vanish and the physical Floquet-frame Hamiltonian is recovered.

The generalized total density operator then obeys
\begin{equation}
\frac{d}{dt}\rho_{SB}(\boldsymbol{\chi},t)
=
-i
\left[
H_{\boldsymbol{\chi}}^{F}(t),
\rho_{SB}(\boldsymbol{\chi},t)
\right]_{\boldsymbol{\chi}},
\label{eq:compact-fcs-total-evolution}
\end{equation}
where the generalized commutator reduces to the ordinary commutator for
$\boldsymbol{\chi}=\boldsymbol{0}$.

Within the Born--Markov approximation and after retaining the relevant resonant contributions, the reduced dynamics becomes time independent. In the Floquet basis, it can be written in vectorized form as
\begin{equation}
\frac{d}{dt}
\left|\rho_S(\boldsymbol{\chi},t)\right\rangle\!\rangle
=
\hat{\mathcal L}(\boldsymbol{\chi})
\left|\rho_S(\boldsymbol{\chi},t)\right\rangle\!\rangle ,
\label{eq:vectorized-master-equation-main}
\end{equation}
with
\begin{equation}
\left|\rho_S(\boldsymbol{\chi},t)\right\rangle\!\rangle
=
\begin{pmatrix}
\rho_{ee} &
\rho_{eg} &
\rho_{ge} &
\rho_{gg}
\end{pmatrix}^{T}.
\end{equation}
Here, $\hat{\mathcal L}(\boldsymbol{\chi})$ denotes the counting-field-dependent Liouvillian superoperator. Its explicit matrix representation and the corresponding transition rates are given in Appendix~\ref{app:vectorized-generator}.

For later convenience, we introduce a linear transformation in Liouville space,
\begin{equation}
\left|\rho'_S(\boldsymbol{\chi},t)\right\rangle\!\rangle
=
U
\left|\rho_S(\boldsymbol{\chi},t)\right\rangle\!\rangle
=
\begin{pmatrix}
z_{\boldsymbol{\chi}} &
q_{\boldsymbol{\chi}} &
x_{\boldsymbol{\chi}} &
\mathcal Z_{\boldsymbol{\chi}}
\end{pmatrix}^{T},
\label{eq:main-liouville-vector}
\end{equation}
with
\begin{subequations}
\label{eq:main-liouville-components}
\begin{align}
z_{\boldsymbol{\chi}}
&=
\rho_{ee}-\rho_{gg},
\\
q_{\boldsymbol{\chi}}
&=
\rho_{ge}-\rho_{eg},
\\
x_{\boldsymbol{\chi}}
&=
\rho_{eg}+\rho_{ge},
\\
\mathcal Z_{\boldsymbol{\chi}}
&=
\rho_{ee}+\rho_{gg}
=
\operatorname{Tr}_S
\rho_S(\boldsymbol{\chi},t).
\end{align}
\end{subequations}
Here, $z_{\boldsymbol{\chi}}$ describes the population imbalance, while
$q_{\boldsymbol{\chi}}$ and $x_{\boldsymbol{\chi}}$ represent the antisymmetric and symmetric coherence combinations, respectively. The fourth component $\mathcal Z_{\boldsymbol{\chi}}$ is the generating function for the energy-transfer statistics.
In this representation,
\begin{equation}
\hat{\mathcal L}'(\boldsymbol{\chi})
=
U
\hat{\mathcal L}(\boldsymbol{\chi})
U^{-1},
\label{eq:main-transformed-liouvillian}
\end{equation}
and the master equation becomes
\begin{equation}
\frac{d}{dt}
\left|\rho'_S(\boldsymbol{\chi},t)\right\rangle\!\rangle
=
\hat{\mathcal L}'(\boldsymbol{\chi})
\left|\rho'_S(\boldsymbol{\chi},t)\right\rangle\!\rangle .
\label{eq:main-transformed-master-equation}
\end{equation}
This form makes the coupling between population and coherence sectors explicit and is therefore particularly convenient for analyzing nonsecular transport.

At zero counting field, the stationary state satisfies
\begin{equation}
\hat{\mathcal L}'(\boldsymbol{0})
\left|\rho'_{S,\mathrm{ss}}\right\rangle\!\rangle
=
0,
\label{eq:main-stationary-equation}
\end{equation}
with
\begin{equation}
\left|\rho'_{S,\mathrm{ss}}\right\rangle\!\rangle
=
\begin{pmatrix}
z_{\mathrm{ss}} &
q_{\mathrm{ss}} &
x_{\mathrm{ss}} &
1
\end{pmatrix}^{T}.
\label{eq:main-stationary-vector}
\end{equation}
The analytical stationary solutions in the nonsecular and secular limits are given in Appendix~\ref{app:steady-state}. 

The steady-state energy current can then be written compactly as
\begin{equation}
J_{\nu,\mathrm{tot}}
=
\boldsymbol e_4^{T}
\hat{\mathcal J}'_{\nu}
\left|\rho'_{S,\mathrm{ss}}\right\rangle\!\rangle ,
\qquad
\boldsymbol e_4^{T}
=
\begin{pmatrix}
0&0&0&1
\end{pmatrix}.
\label{eq:main-current-compact}
\end{equation}
For the present model, the fourth row of the current superoperator takes the form
\begin{equation}
\boldsymbol e_4^{T}
\hat{\mathcal J}'_{\nu}
=
\begin{pmatrix}
K_{\nu,z}&0&K_{\nu,x}&Q_\nu
\end{pmatrix},
\label{eq:main-current-row}
\end{equation}
and hence
\begin{equation}
J_{\nu}
=
K_{\nu,z}z_{\mathrm{ss}}
+
K_{\nu,x}x_{\mathrm{ss}}
+
Q_\nu .
\label{eq:main-current-components}
\end{equation}
Here,
\begin{subequations}
\label{eq:main-stationary-observables}
\begin{align}
z_{\mathrm{ss}}
&=
\rho_{ee}^{\prime\,\mathrm{ss}}
-
\rho_{gg}^{\prime\,\mathrm{ss}},
\\
x_{\mathrm{ss}}
&=
\rho_{eg}^{\prime\,\mathrm{ss}}
+
\rho_{ge}^{\prime\,\mathrm{ss}},
\end{align}
\end{subequations}
represent the stationary Floquet population imbalance and the real part of the stationary Floquet coherence, respectively. The coefficients
$K_{\nu,z}$, $K_{\nu,x}$, and $Q_\nu$ are determined by the bath-resolved derivatives of the tilted Liouvillian and are derived explicitly in Appendix~\ref{app:steady-current}.

For the nonsecular dynamics, the steady-state energy current can be expressed as
\begin{equation}
J_\nu^{\rm NS}
=
K_{\nu,z}z_{\rm ss}^{\rm NS}
+
K_{\nu,x}x_{\rm ss}^{\rm NS}
+
Q_\nu ,
\label{eq:main-NS-current}
\end{equation}
where the term proportional to $x_{\rm ss}^{\rm NS}$ represents the explicit contribution of the stationary Floquet coherence. In addition, population and coherence sectors remain coupled in the nonsecular dynamics, so that coherence can also affect the current indirectly through its modification of the stationary population imbalance $z_{\rm ss}^{\rm NS}$.

Under the secular approximation, the population and coherence sectors are decoupled, and the stationary current reduces to
\begin{equation}
J_\nu^{\rm sec}
=
K_{\nu,z}z_{\rm ss}^{\rm sec}
+
Q_\nu .
\label{eq:main-secular-current}
\end{equation}
The difference between $J_\nu^{\rm NS}$ and $J_\nu^{\rm sec}$ therefore reflects both the explicit coherence contribution and the coherence-induced modification of the stationary populations. The detailed analytical decomposition is given in Appendix~\ref{app:steady-current}.

\section{Results and Discussion}
\label{results}

In this section, we investigate the steady-state energy currents flowing through the left and right reservoirs and compare the predictions of the nonsecular and secular treatments. Our main focus is on how the interplay between periodic driving, dissipation, and Floquet coherence modifies the transport properties. Unless otherwise stated, the bare transition frequency is used as the energy unit,
$\omega_0=1$. The system--bath coupling strengths are fixed at
$\alpha_L=\alpha_R=0.01$, and the high-frequency cutoffs are taken as
$\omega_{c,L}=\omega_{c,R}=10\omega_0$ throughout the calculations.

We first consider the case in which both reservoirs are characterized by Ohmic spectral densities, $\gamma_{\nu}(\omega)
=
\alpha_{\nu}\omega
\exp\left(-\frac{\omega}{\omega_{c,\nu}}\right)$. This provides a useful reference for examining the role of nonsecular effects. As derived above, the two reservoirs probe different Floquet transition frequencies. The left bath contributes through three finite-frequency channels,
$\omega_1=\omega_d$, $\omega_2=\omega_d-\Omega_r$, and
$\omega_3=\omega_d+\Omega_r$, whereas the right bath contains a finite-frequency channel at $\Omega_r$ and a longitudinal zero-frequency channel, with the corresponding symmetric-noise contribution denoted by,
\begin{equation}
d_R
=
s_R(0)
=
2\pi
\lim_{\omega\rightarrow0^+}
\gamma_R(\omega)
\coth\left(\frac{\omega}{2T_R}\right).
\label{eq:dR-ohmic-results}
\end{equation}
For an Ohmic spectrum,
$\gamma_R(\omega)\propto\omega$, the spectral density itself vanishes as
$\omega\rightarrow0$, while the thermal factor behaves as
$\coth(\omega/2T_R)\simeq2T_R/\omega$. Their product therefore remains finite, yielding
$d_R=4\pi\alpha_R T_R .$
Thus, despite $\gamma_R(0)=0$, the Ohmic bath retains finite zero-frequency symmetric noise, which modifies the steady state and consequently affects the energy currents.

\begin{figure*}[tbph]
	\includegraphics[width=\textwidth]{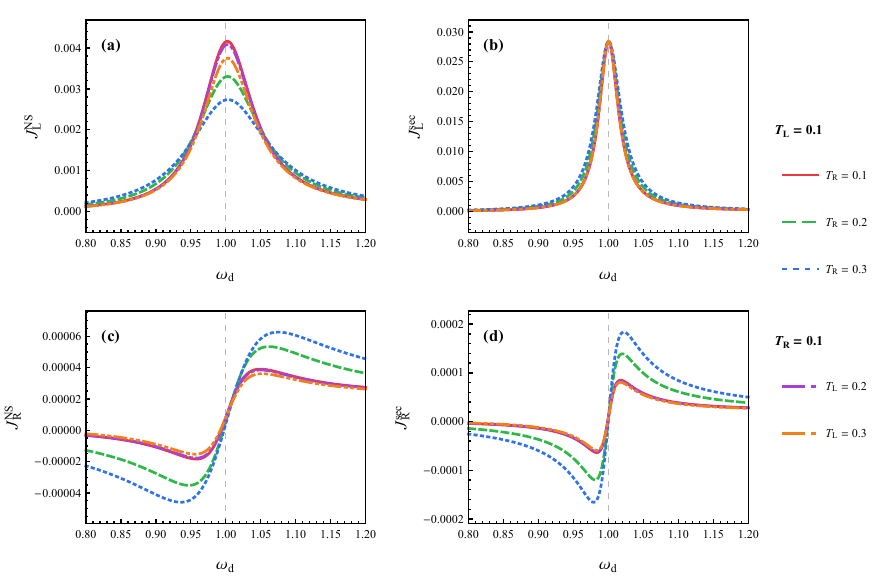}
\caption{
Steady-state energy currents as functions of the driving frequency $\omega_d$ for Ohmic left and right baths at $A=0.02$.
Panels (a) and (b) show the nonsecular and secular left-bath currents, $J_L^{\rm NS}$ and $J_L^{\rm sec}$, respectively, while panels (c) and (d) show the corresponding right-bath currents, $J_R^{\rm NS}$ and $J_R^{\rm sec}$.
The five temperature configurations $(T_L,T_R)$ indicated in the figure are used in all panels.
The bath coupling strengths and cutoff frequencies are $\alpha_L=\alpha_R=0.01$ and $\omega_{c,L}=\omega_{c,R}=10\omega_0$, respectively.
The vertical dashed line marks the bare resonance $\omega_d=\omega_0=1$.
}
\label{fig:ohmic-current}
\end{figure*}

Figure~\ref{fig:ohmic-current} shows the steady-state energy currents as functions of the driving frequency $\omega_d$ for a weak driving amplitude $A=0.02$. For weaker driving, the Floquet splitting $\Omega_r$ approaches zero, causing the left-bath channels $\omega_d$ and $\omega_d\pm\Omega_r$ to become nearly degenerate and the right-bath channel at $\Omega_r$ to approach zero frequency. When these splittings become comparable to the dissipative linewidths, cross-frequency terms can no longer be consistently discarded, and the full secular approximation may substantially modify the steady-state coherences and energy currents, as emphasized in recent generalized and partially secularized Floquet treatments \cite{Magazzu2026GFR,Tude2026PartialSecularization,Akbari2026FloquetGME}. Note that energy flow into the bath is defined as positive (negative values correspond to outflow), in accordance with the standard sign convention of full-counting statistics for open quantum systems. To examine the response to a thermal bias, we consider five temperature configurations,
$(T_L,T_R)=(0.1,0.1)$, $(0.1,0.2)$, $(0.1,0.3)$, $(0.2,0.1)$, and $(0.3,0.1)$, covering three representative situations: thermal equilibrium ($T_L=T_R$), a colder left bath ($T_L<T_R$), and a hotter left bath ($T_L>T_R$). Figures~\ref{fig:ohmic-current}(a) and ~\ref{fig:ohmic-current}(b) show the left-bath currents obtained within the nonsecular and secular treatments, respectively, while Figs.~\ref{fig:ohmic-current}(c) and ~\ref{fig:ohmic-current}(d) show the corresponding right-bath currents.

For the left-bath current shown in Figs.~\ref{fig:ohmic-current}(a) and \ref{fig:ohmic-current}(b), both the nonsecular and secular treatments exhibit a pronounced resonance around $\omega_d\simeq\omega_0$, with essentially the same resonance position. The two treatments nevertheless differ substantially in both magnitude and line shape. The secular current $J_L^{\rm sec}$ displays a sharp resonance peak and depends only weakly on either bath temperature, with the five temperature configurations producing nearly overlapping curves. By contrast, the nonsecular current $J_L^{\rm NS}$ is broader and smaller near resonance and shows a pronounced dependence on the right-bath temperature $T_R$, while its dependence on the left-bath temperature $T_L$ remains comparatively weak. This asymmetric temperature sensitivity reflects the distinct roles played by the two baths in the nonsecular dynamics. In particular, both $J_L$ and $J_R$ are more sensitive to variations of $T_R$ than to those of $T_L$, indicating an asymmetric thermal response associated with the noncommuting bath couplings and the additional longitudinal channel of the right bath. Such a bath-asymmetric response is closely related to the noncommuting transport characteristics of the model.

The right-bath current exhibits a qualitatively different, dispersive-like dependence on the driving frequency, as shown in Figs.~\ref{fig:ohmic-current}(c) and \ref{fig:ohmic-current}(d). In both treatments, $J_R$ changes sign near resonance, from negative values on the red-detuned side to positive values on the blue-detuned side, indicating that the current reversal is a robust feature of the driven Floquet dynamics. The right-bath current is primarily sensitive to the right-bath temperature $T_R$, whereas varying the left-bath temperature $T_L$ produces only a relatively small change. This temperature selectivity is particularly evident in the nonsecular result, where increasing $T_R$ strongly modifies both the magnitude and the near-resonant profile of $J_R^{\rm NS}$. The secular treatment preserves the overall current-reversal structure but generally yields a larger current magnitude and a sharper frequency dependence.

These results show that the secular approximation captures the main Floquet resonance and the qualitative current-reversal behavior, while noticeably modifying the magnitude and line shape of the steady-state energy currents. The Ohmic right bath contributes a finite zero-frequency term $d_R$, associated with the longitudinal coupling channel. This zero-frequency symmetric noise modifies the stationary state and can smooth the transport signatures arising from finite-frequency nonsecular interference. The Ohmic results therefore reflect an interplay between the zero-frequency bath contribution and the finite-frequency nonsecular coupling among Floquet channels.

To eliminate the zero-frequency symmetric-noise contribution while preserving the finite-frequency response, we suppress the infrared part of the right-bath spectrum. Specifically, we introduce an infrared-suppressed Ohmic (IS-Ohmic) spectral density,
\begin{equation}
\gamma_R^{\rm IS}(\omega)
=
\alpha_R\omega
e^{-\omega/\omega_{c,R}}
\frac{\omega^4}{\omega^4+\omega_*^4},
\label{eq:IS-ohmic-spectrum}
\end{equation}
with $\omega_*=10^{-3}\omega_0$. For $\omega\gg\omega_*$, the spectrum approaches the conventional Ohmic form, whereas in the infrared limit
\begin{equation}
\gamma_R^{\rm IS}(\omega)\propto\omega^5,
\qquad
\omega\ll\omega_* .
\end{equation}
It follows that
\begin{equation}
\gamma_R^{\rm IS}(\omega)
\coth\left(\frac{\omega}{2T_R}\right)
\propto\omega^4
\rightarrow0,
\end{equation}
so that $d_R=s_R(0)=0$.
We have also verified that applying the same infrared suppression to the left-bath spectrum produces only negligible changes in the energy currents. This is expected because the left bath couples only through finite-frequency Floquet channels and does not contain the longitudinal zero-frequency contribution present in the right bath. We therefore modify only the right-bath spectrum in the following calculations. This procedure removes the zero-frequency contribution while preserving the finite-frequency transport channels, allowing the remaining differences between the nonsecular and secular currents to be attributed to finite-frequency nonsecular effects.
 
\begin{figure*}[tbph]
\includegraphics[width=\textwidth]{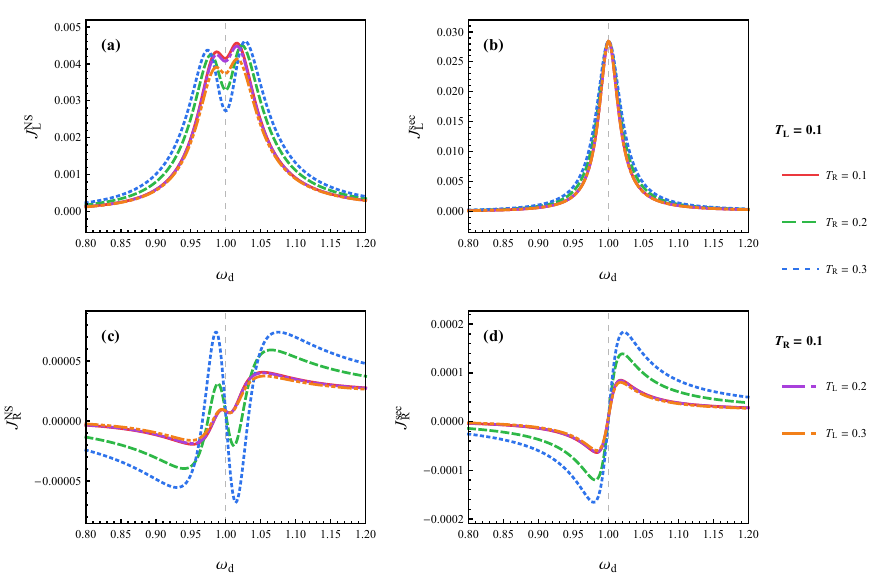}
\caption{
Steady-state energy currents as functions of the driving frequency $\omega_d$ for $A=0.02$. The left bath is Ohmic, while the right bath is described by the infrared-suppressed Ohmic spectrum with $d_R=0$.
Panels (a) and (b) show the nonsecular and secular left-bath currents, $J_L^{\rm NS}$ and $J_L^{\rm sec}$, respectively, for $T_L=0.1$ and $T_R=0.1,\,0.2,\,0.3$.
Panels (c) and (d) show the corresponding right-bath currents, $J_R^{\rm NS}$ and $J_R^{\rm sec}$, respectively, for $T_R=0.1$ and $T_L=0.1,\,0.2,\,0.3$.
The bath coupling strengths and cutoff frequencies are $\alpha_L=\alpha_R=0.01$ and $\omega_{c,L}=\omega_{c,R}=10\omega_0$, respectively.
The vertical dashed line marks the bare resonance $\omega_d=\omega_0=1$.
}
\label{fig:left_ohmic_right_crossover}
\end{figure*}

Figure~\ref{fig:left_ohmic_right_crossover} shows the steady-state energy currents for the weak-driving case $A=0.02$. The left bath remains Ohmic, while the right bath is described by the infrared-suppressed Ohmic spectrum introduced above, for which $d_R=0$.
A useful first observation is that removing the zero-frequency contribution has almost no effect on the secular currents. Both $J_L^{\rm sec}$ and $J_R^{\rm sec}$ retain essentially the same line shapes as in the fully Ohmic case. This is consistent with the fact that, once the secular approximation is imposed, the stationary transport is governed by the finite-frequency population-transfer channels, while the zero-frequency contribution does not directly enter the steady-state population current.

The situation is markedly different in the nonsecular treatment. Setting $d_R=0$ produces substantial changes in both bath currents, revealing structures that were largely smoothed out in the Ohmic case. For the left bath, $J_L^{\rm NS}$ remains positive over the entire frequency range, but the single resonant peak is replaced by a pronounced dip around $\omega_d\simeq\omega_0$, accompanied by two neighboring maxima. By contrast, the secular result $J_L^{\rm sec}$ retains a single sharp resonance peak. The split-peak structure therefore reflects a genuinely nonsecular modification of the resonance profile.

The effect is even more striking for the right bath. While $J_R^{\rm sec}$ preserves a simple dispersive crossover from negative to positive current across resonance, $J_R^{\rm NS}$ develops a strongly nonmonotonic near-resonant structure with additional extrema and multiple sign reversals. Starting from the red-detuned side, the current changes from negative to positive, becomes negative again close to resonance, and finally turns positive on the blue-detuned side. The nonsecular dynamics thus produces alternating cooling and heating windows within a narrow frequency interval around resonance.

These pronounced structures originate from finite-frequency nonsecular interference and the associated coupling between populations and Floquet coherences. Near resonance, the stationary coherence is enhanced and feeds back on the population dynamics, thereby reshaping the net energy current. In the fully Ohmic case, the finite zero-frequency contribution $d_R$ modifies the stationary state and smooths these coherence-sensitive features. Removing $d_R$ therefore exposes the underlying finite-frequency nonsecular transport more clearly, accounting for the split-peak structure in $J_L^{\rm NS}$ and the multiple current reversals in $J_R^{\rm NS}$.

\begin{figure*}[tbph]
\includegraphics[width=\textwidth]{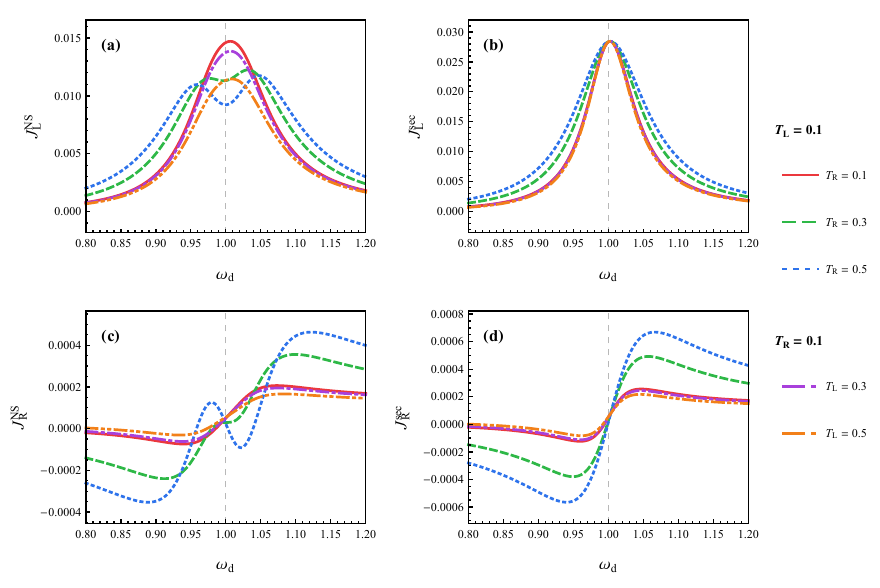}
\caption{
Steady-state energy currents as functions of the driving frequency $\omega_d$ for $A=0.05$. The left bath is Ohmic, while the right bath is described by the infrared-suppressed Ohmic spectrum with $d_R=0$.
Panels (a) and (b) show the nonsecular and secular left-bath currents, $J_L^{\rm NS}$ and $J_L^{\rm sec}$, respectively, while panels (c) and (d) show the corresponding right-bath currents, $J_R^{\rm NS}$ and $J_R^{\rm sec}$.
The temperature configurations are $(T_L,T_R)=(0.1,0.1)$, $(0.1,0.3)$, $(0.1,0.5)$, $(0.3,0.1)$, and $(0.5,0.1)$.
The bath coupling strengths and cutoff frequencies are $\alpha_L=\alpha_R=0.01$ and $\omega_{c,L}=\omega_{c,R}=10\omega_0$, respectively.
The vertical dashed line marks the bare resonance $\omega_d=\omega_0=1$.
}
\label{fig:left_ohmic_right_IS_A005}
\end{figure*}

We next increase the driving amplitude to $A=0.05$ and consider larger thermal biases, as shown in Fig.~\ref{fig:left_ohmic_right_IS_A005}. The left bath remains Ohmic and the right bath is described by the infrared-suppressed Ohmic spectrum with $d_R=0$. Compared with the weak-driving case $A=0.02$, the nonsecular signatures remain clearly visible but become smoother, indicating the onset of a crossover toward the secular regime.
For the left bath, the secular current $J_L^{\rm sec}$ retains a single smooth resonance peak centered near $\omega_d\simeq\omega_0$ and changes only moderately with temperature bias. The nonsecular current $J_L^{\rm NS}$, by contrast, exhibits a stronger temperature dependence. As $T_R$ increases, the resonant current is suppressed and the line shape evolves from a single peak toward a broadened split-peak structure. Thus, finite-frequency nonsecular interference continues to reshape the left-bath resonance, although the pronounced central dip observed at $A=0.02$ is less prominent.

A similar trend appears in the right-bath current. The secular result $J_R^{\rm sec}$ preserves the smooth dispersive crossover from negative current on the red-detuned side to positive current on the blue-detuned side. In contrast, $J_R^{\rm NS}$ develops additional near-resonant extrema and sign changes, particularly for larger temperature differences. These structures are less pronounced than in the $A=0.02$ case but remain a clear signature of finite-frequency nonsecular interference and population--coherence coupling.
Overall, the results at $A=0.05$ represent an intermediate regime: nonsecular effects remain appreciable, especially under larger thermal bias, while the difference between the nonsecular and secular currents begins to decrease as the Floquet splitting increases.

\begin{figure*}[tbph]
\includegraphics[width=\textwidth]{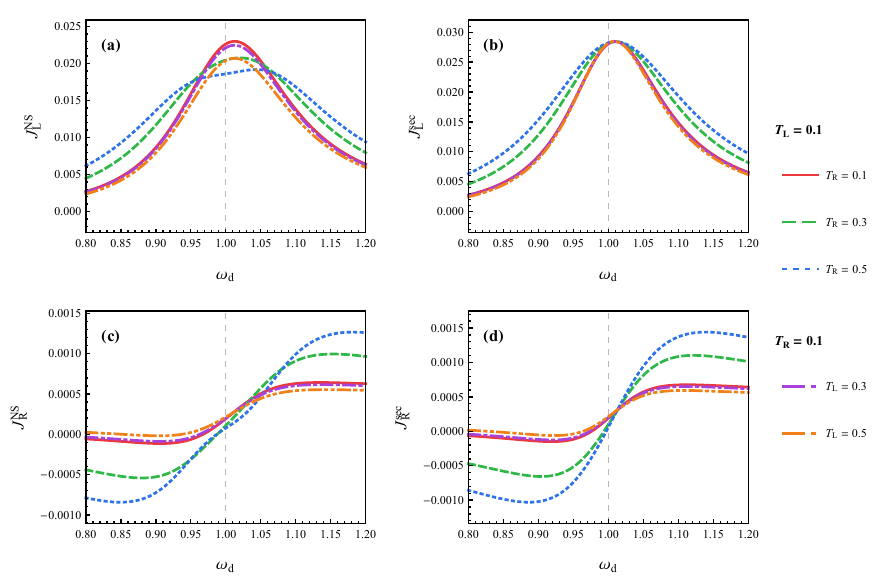}
\caption{
Steady-state energy currents as functions of the driving frequency $\omega_d$ for $A=0.1$. The left bath is Ohmic, while the right bath is described by the infrared-suppressed Ohmic spectrum with $d_R=0$.
Panels (a) and (b) show the nonsecular and secular left-bath currents, $J_L^{\rm NS}$ and $J_L^{\rm sec}$, respectively, while panels (c) and (d) show the corresponding right-bath currents, $J_R^{\rm NS}$ and $J_R^{\rm sec}$.
The temperature configurations are $(T_L,T_R)=(0.1,0.1)$, $(0.1,0.3)$, $(0.1,0.5)$, $(0.3,0.1)$, and $(0.5,0.1)$.
The bath coupling strengths and cutoff frequencies are $\alpha_L=\alpha_R=0.01$ and $\omega_{c,L}=\omega_{c,R}=10\omega_0$, respectively.
The vertical dashed line marks the bare resonance $\omega_d=\omega_0=1$.
}
\label{fig:left_ohmic_right_IS_A01}
\end{figure*}

We finally increase the driving amplitude to $A=0.1$, while keeping the same temperature configurations as in the $A=0.05$ case. The corresponding energy currents are shown in Fig.~\ref{fig:left_ohmic_right_IS_A01}. At this stronger driving, the nonsecular and secular predictions become much closer for both baths.

For the left bath, Figs.~\ref{fig:left_ohmic_right_IS_A01}(a) and \ref{fig:left_ohmic_right_IS_A01}(b) display similar broad single-resonance profiles around $\omega_d\simeq\omega_0$. The resonant suppression and split-peak structure characteristic of $J_L^{\rm NS}$ at weaker driving are no longer evident, leaving only modest quantitative differences between the two treatments. Likewise, the right-bath currents in Figs.~\ref{fig:left_ohmic_right_IS_A01}(c) and \ref{fig:left_ohmic_right_IS_A01}(d) exhibit nearly the same smooth crossover from negative current on the red-detuned side to positive current on the blue-detuned side. The additional near-resonant extrema and multiple current reversals found at weaker driving have disappeared.

This progressive convergence can be understood from the increase of the Floquet quasienergy splitting $\Omega_r$ with driving strength. As $\Omega_r$ increases, the relevant Floquet--Bohr frequencies become better separated and the cross-frequency terms retained in the nonsecular treatment become less important for the stationary dynamics. The secular approximation therefore becomes increasingly accurate.

Taken together, the results for $A=0.02$, $0.05$, and $0.1$ reveal a systematic crossover with increasing driving strength. At $A=0.02$, finite-frequency nonsecular interference produces pronounced coherence-sensitive structures, including the split left-bath resonance and multiple right-bath current reversals. These features remain visible but are already smoother at $A=0.05$. By $A=0.1$, they are largely suppressed and the nonsecular and secular currents become nearly indistinguishable. The evolution with $A$ thus directly demonstrates how increasing Floquet-frequency separation progressively suppresses nonsecular channel interference in the steady-state energy transport.

\section{Conclusion}
\label{conclusion}

We have investigated steady-state energy transport in a periodically driven two-level system coupled to two thermal baths through the noncommuting operators $\sigma_x$ and $\sigma_z$. Combining a canonical transformation, Floquet theory, and full counting statistics, we derived the stationary energy currents within both nonsecular and secular master-equation treatments and identified how the distinct bath-coupling channels control the transport response.

A central feature of this model is the coexistence of finite-frequency Floquet channels and a longitudinal zero-frequency contribution in the right bath. For an Ohmic spectrum, the corresponding symmetric-noise term $d_R=s_R(0)$ remains finite and modifies the stationary state and energy currents. By introducing an infrared-suppressed Ohmic spectrum with $d_R=0$ while preserving the finite-frequency response, we were able to separate zero-frequency bath effects from finite-frequency nonsecular processes.

Our results show that the zero-frequency contribution does not generate the characteristic nonsecular transport structures; rather, it tends to smooth them. Once $d_R$ is removed, finite-frequency nonsecular interference becomes clearly visible. In the weak-driving regime, this produces a split resonance in the left-bath current and additional extrema and multiple current reversals in the right-bath current. These features originate from the coupling between populations and Floquet coherences and therefore represent genuine coherence-sensitive transport effects.

The importance of these nonsecular processes is controlled by the Floquet frequency separation. As the driving amplitude increases, the quasienergy splitting $\Omega_r$ grows, the relevant Floquet--Bohr frequencies become better resolved, and cross-frequency couplings contribute progressively less to the stationary dynamics. The evolution from $A=0.02$ to $A=0.1$ thus reveals a systematic crossover from a coherence-sensitive nonsecular regime to a regime in which the secular and nonsecular descriptions yield nearly identical energy currents.

These results provide a frequency-resolved picture of coherence-assisted energy transport in driven open quantum systems. More broadly, they show that separating zero-frequency environmental noise from finite-frequency Floquet interference is essential for identifying the physical origin of coherence-sensitive transport signatures and for assessing when a secular description of driven quantum thermal transport is reliable.

\begin{acknowledgments}
X.-F. Cao acknowledges support from the Fujian Province Natural Science
Foundation under Grant No. 2022J01008. We also acknowledge financial support
from the NSFC of China (Grant Nos. 11675133, 11704093, 11535011, and
11874170).
\end{acknowledgments}


\appendix

\section{Time-Dependent Unitary Transformation and the NRWA Effective Hamiltonian}
\label{app:nrwa-transformation}

To incorporate the leading effects of the counter-rotating driving terms, we apply a time-dependent unitary transformation and subsequently perform a controlled harmonic truncation. This Appendix gives the detailed derivation of the unitary-transformed Hamiltonian in Eq.~\eqref{eq:unitary-transformed-hamiltonian}.  Since $[S(t),\dot S(t)]=0$, the second term in Eq.~\eqref{eq:unitary-transformed-hamiltonian} reduces to
\begin{equation}
i\left[\partial_t e^{S(t)}\right]e^{-S(t)}
=i\dot S(t)
=-A\xi\cos(\omega_dt)\sigma_x.
\label{eq:transformation-derivative}
\end{equation}
Using the collective bath operators, the transformed Hamiltonian can be written as
\begin{equation}
\begin{aligned}
H'(t)
={}&
\left(\frac{\omega_0}{2}+\hat B_R\right)
\Big\{
\cos\!\left[\zeta\sin(\omega_d t)\right]\sigma_z
\\
&\qquad\qquad
+\sin\!\left[\zeta\sin(\omega_d t)\right]\sigma_y
\Big\}
\\
&+
A(1-\xi)\cos(\omega_d t)\sigma_x
+H_B+\hat B_L\sigma_x .
\end{aligned}
\label{eq:exact-transformed-hamiltonian}
\end{equation}
To separate the leading and higher harmonics, we employ the Jacobi--Anger expansions
\begin{align}
\cos\left(\zeta\sin\theta\right)
&=
J_0(\zeta)
+
2\sum_{n=1}^{\infty}
J_{2n}(\zeta)\cos(2n\theta),
\label{eq:jacobi-anger-cos}\\
\sin\left(\zeta\sin\theta\right)
&=
2\sum_{n=0}^{\infty}
J_{2n+1}(\zeta)
\sin\left[(2n+1)\theta\right],
\label{eq:jacobi-anger-sin}
\end{align}
where $J_n(\zeta)$ denotes the Bessel function of the first kind of order $n$. The transformed Hamiltonian is decomposed into the leading- and higher-harmonic parts,
\begin{equation}
H'(t)=H'_0(t)+H'_1(t),
\label{eq:transformed-decomposition}
\end{equation}
where $H'_0(t)$ retains the static and first-harmonic contributions, while $H'_1(t)$ contains all higher harmonics. Explicitly,
\begin{equation}
\begin{aligned}
H'_0(t)
={}&
\frac{\omega_0}{2}J_0(\zeta)\sigma_z
+\omega_0J_1(\zeta)\sin(\omega_d t)\sigma_y
\\
&+
A(1-\xi)\cos(\omega_d t)\sigma_x
+H_B+\hat B_L\sigma_x
\\
&+
\hat B_R
\left[
J_0(\zeta)\sigma_z
+
2J_1(\zeta)\sin(\omega_d t)\sigma_y
\right],
\end{aligned}
\label{eq:leading-harmonic-separated}
\end{equation}
whereas the higher-harmonic contribution is
\begin{equation}
\begin{aligned}
H'_1(t)
={}&
\left(\omega_0+2\hat B_R\right)
\sum_{n=1}^{\infty}
J_{2n}(\zeta)
\cos(2n\omega_d t)\sigma_z
\\
&+
\left(\omega_0+2\hat B_R\right)
\sum_{n=1}^{\infty}
J_{2n+1}(\zeta)
\sin\!\left[(2n+1)\omega_d t\right]\sigma_y .
\end{aligned}
\label{eq:higher-harmonic-hamiltonian}
\end{equation}

Up to Eq.~\eqref{eq:transformed-decomposition}, the transformation is exact. We then adopt the leading-harmonic (single-photon) approximation by neglecting $H'_1(t)$, thereby discarding harmonics $n\omega_d$ with $n\geq2$. This approximation is appropriate in the weak- and intermediate-driving regimes, where the corresponding higher-order Bessel coefficients remain small \cite{cr2,cr4}. Importantly, the term $2\hat B_RJ_1(\zeta)\sin(\omega_d t)\sigma_y$ belongs to the retained first harmonic in $H'_0(t)$ and is therefore kept.

The auxiliary parameter $\xi$ is determined by requiring the two system-driving terms in Eq.~\eqref{eq:leading-harmonic-separated} to have the same amplitude. This gives the self-consistency condition
\begin{equation}
A(1-\xi)
=
\omega_0J_1(\zeta)
=
\frac{\widetilde A}{2},
\qquad
\zeta=\frac{2A\xi}{\omega_d},
\label{eq:self-consistency-xi}
\end{equation}
where $\widetilde A$ denotes the renormalized driving amplitude. Equation~\eqref{eq:self-consistency-xi} is imposed only on the system part of the Hamiltonian; the bath operator $\hat B_R$ does not enter the scalar self-consistency condition.

\section{Vectorized construction and solution of the Counting-Field-Dependent master equation}
\label{app:vectorized-generator}

In this appendix, we derive the counting-field-dependent Floquet--Redfield generator and its stationary solution. We write the Floquet-frame Hamiltonian as
\begin{equation}
H_{\boldsymbol{\chi}}^{F}(t)
=
H_S^{F}
+
H_B
+
V_{\boldsymbol{\chi}}^{F}(t),
\label{eq:fcs-hamiltonian-decomposition}
\end{equation}
with
\begin{equation}
V_{\boldsymbol{\chi}}^{F}(t)
=
\sum_{\nu=L,R}
\hat B_{\nu}(\chi_\nu)
S_{\nu}^{F}(t),
\label{eq:fcs-interaction-hamiltonian}
\end{equation}
where $V_{\boldsymbol{\chi}}^{F}(t)$ is the counting-field-dependent system--bath interaction.

We then transform Eq.~\eqref{eq:compact-fcs-total-evolution} to the interaction picture with respect to
\(H_{S}^{F}+H_{B}\).
The interaction-picture generalized density operator obeys
\begin{equation}
\frac{d}{dt}
\widetilde{\rho}_{SB}(\boldsymbol{\chi},t)
=
-i
\left[
\widetilde{V}_{\boldsymbol{\chi}}^{F}(t),
\widetilde{\rho}_{SB}(\boldsymbol{\chi},t)
\right]_{\boldsymbol{\chi}},
\label{eq:fcs-interaction-picture-eom}
\end{equation}
where
\begin{equation}
\widetilde{V}_{\boldsymbol{\chi}}^{F}(t)
=
e^{i(H_{S}^{F}+H_{B})t}
V_{\boldsymbol{\chi}}^{F}(t)
e^{-i(H_{S}^{F}+H_{B})t}.
\label{eq:interaction-picture-interaction}
\end{equation}
Iterating Eq.~\eqref{eq:fcs-interaction-picture-eom} to second order in the system--bath coupling, tracing over the baths, and invoking the Born approximation,
\begin{equation}
\widetilde{\rho}_{SB}(\boldsymbol{\chi},t)
\simeq
\widetilde{\rho}_{S}(\boldsymbol{\chi},t)
\otimes
\rho_{B,L}
\otimes
\rho_{B,R},
\label{eq:born-approximation}
\end{equation}
together with the Markov approximation, yields
\begin{align}
\frac{d}{dt}
\widetilde{\rho}_{S}(\boldsymbol{\chi},t)
={}&
-\int_{0}^{\infty} d\tau\,
\operatorname{Tr}_{B}
\Big\{
\big[
\widetilde{V}_{\boldsymbol{\chi}}^{F}(t),
\nonumber\\
&\qquad
\big[
\widetilde{V}_{\boldsymbol{\chi}}^{F}(t-\tau),
\widetilde{\rho}_{S}(\boldsymbol{\chi},t)\otimes\rho_{B}
\big]_{\boldsymbol{\chi}}
\big]_{\boldsymbol{\chi}}
\Big\}.
\label{eq:fcs-born-markov-master-equation}
\end{align}
The bath states are stationary under their free Hamiltonians and therefore require no interaction-picture notation.

We next express the system operators in the Floquet eigenbasis,
\begin{equation}
H_S^{F}|\phi_m\rangle
=
\varepsilon_m|\phi_m\rangle,
\qquad
m=e,g.
\end{equation}
At this stage, no secular approximation with respect to the quasienergy splitting is imposed, so the population--coherence coupling terms are retained. Transforming back to the Schr\"odinger picture, the reduced dynamics takes the Liouville-space form
\begin{equation}
\frac{d}{dt}
|\rho_S(\boldsymbol{\chi},t)\rangle\rangle
=
\hat{\mathcal L}(\boldsymbol{\chi})
|\rho_S(\boldsymbol{\chi},t)\rangle\rangle,
\label{sue}
\end{equation}
where $\hat{\mathcal L}(\boldsymbol{\chi})$ is the counting-field-dependent Liouvillian. We use the row-wise vectorization
\begin{equation}
|\rho_S(\boldsymbol{\chi},t)\rangle\rangle
=
\begin{pmatrix}
\rho_{ee} &
\rho_{eg} &
\rho_{ge} &
\rho_{gg}
\end{pmatrix}^{T}.
\label{eq:fcs-density-vectorization}
\end{equation}

The counting-field-dependent Liouvillian is decomposed as
\begin{equation}
\hat{\mathcal L}(\boldsymbol{\chi})
=
\hat{\mathcal L}_S
+
\sum_{\nu=L,R}
\hat{\mathcal D}_{\nu,\chi_\nu},
\label{eq:appB-generator-decomposition}
\end{equation}
with the coherent contribution
\begin{equation}
\hat{\mathcal L}_S
=
-i
\left[
H_S^F\otimes I_2
-
I_2\otimes
\left(H_S^F\right)^T
\right].
\label{eq:appB-coherent-generator}
\end{equation}
Within the Born--Markov approximation, the dissipative contribution from bath $\nu$ reads
\begin{align}
\hat{\mathcal D}_{\nu,\chi_\nu}(t)
=
-\int_0^\infty d\tau\,
\Big\{&
C_\nu(\tau)
\left[
S_\nu(t)S_\nu(t,\tau)\otimes I_2
\right]
\nonumber\\
&+
C_\nu(-\tau)
\left[
I_2\otimes
\big(
S_\nu(t,\tau)S_\nu(t)
\big)^T
\right]
\nonumber\\
&-
C_{\nu,\chi_\nu}(-\tau)
\left[
S_\nu(t)\otimes S_\nu^T(t,\tau)
\right]
\nonumber\\
&-
C_{\nu,\chi_\nu}(\tau)
\left[
S_\nu(t,\tau)\otimes S_\nu^T(t)
\right]
\Big\},
\label{eq:appB-vectorized-dissipator}
\end{align}
where
\[
S_\nu(t,\tau)
=
e^{-iH_S^F\tau}
S_\nu^F(t-\tau)
e^{iH_S^F\tau}
\]
is the backward-propagated system operator. The counting-field-dependent bath correlation function is
\begin{align}
C_{\nu,\chi_\nu}(\tau)
=
\int_0^\infty d\omega\,
\mathcal J_\nu(\omega)
\Big\{&
[n_\nu(\omega)+1]
e^{-i\omega\tau+i\chi_\nu\omega}
\nonumber\\
&+
n_\nu(\omega)
e^{i\omega\tau-i\chi_\nu\omega}
\Big\},
\label{eq:appB-counted-correlation}
\end{align}
with
\begin{equation}
\mathcal J_\nu(\omega)
=
\sum_k
|g_{k,\nu}|^2
\delta(\omega-\omega_{k,\nu}),
\qquad
n_\nu(\omega)
=
\frac{1}{e^{\omega/T_\nu}-1},
\label{eq:appB-spectral-bose}
\end{equation}
denoting the bath spectral density and Bose--Einstein distribution, respectively. At zero counting field,
\begin{equation}
C_{\nu,0}(\tau)=C_\nu(\tau),
\end{equation}
recovering the standard bath correlation function.

To separate the population and coherence sectors, we introduce the linear transformation
\begin{equation}
U=
\begin{pmatrix}
1&0&0&-1\\
0&-1&1&0\\
0&1&1&0\\
1&0&0&1
\end{pmatrix},
\qquad
U^{-1}=\frac{1}{2}U^{T},
\label{eq:appB-U}
\end{equation}
and define
\begin{equation}
|\rho_S'(\boldsymbol{\chi},t)\rangle\rangle
=
U|\rho_S(\boldsymbol{\chi},t)\rangle\rangle
=
\begin{pmatrix}
z_{\boldsymbol{\chi}} &
q_{\boldsymbol{\chi}} &
x_{\boldsymbol{\chi}} &
Z_{\boldsymbol{\chi}}
\end{pmatrix}^{T},
\label{eq:appB-transformed-vector}
\end{equation}
where
\begin{subequations}
\label{eq:appB-components}
\begin{align}
z_{\boldsymbol{\chi}}
&=
\rho_{ee}-\rho_{gg},
&
q_{\boldsymbol{\chi}}
&=
\rho_{ge}-\rho_{eg},
\label{eq:appB-zq}
\\
x_{\boldsymbol{\chi}}
&=
\rho_{eg}+\rho_{ge},
&
Z_{\boldsymbol{\chi}}
&=
\rho_{ee}+\rho_{gg}.
\label{eq:appB-xZ}
\end{align}
\end{subequations}
Here, $z_{\boldsymbol{\chi}}$ and $Z_{\boldsymbol{\chi}}$ characterize the population sector, whereas $x_{\boldsymbol{\chi}}$ and $q_{\boldsymbol{\chi}}$ represent the coherence sector. The master equation then becomes
\begin{equation}
\frac{d}{dt}
|\rho_S'(\boldsymbol{\chi},t)\rangle\rangle
=
\hat{\mathcal L}'(\boldsymbol{\chi})
|\rho_S'(\boldsymbol{\chi},t)\rangle\rangle,
\label{eq:tilted-liouville-equation}
\end{equation}
with
\begin{equation}
\hat{\mathcal L}'(\boldsymbol{\chi})
=
U\hat{\mathcal L}(\boldsymbol{\chi})U^{-1}.
\label{eq:appB-transformed-generator}
\end{equation}

Before giving the explicit form of $\hat{\mathcal L}'(\boldsymbol{\chi})$, we introduce the rate functions entering the Liouvillian. For bath $\nu=L,R$, the two-sided transition rate is
\begin{equation}
\gamma_\nu(\omega)
=
\begin{cases}
2\pi\mathcal J_\nu(\omega)
\left[n_\nu(\omega)+1\right],
& \omega>0,
\\[1mm]
2\pi\mathcal J_\nu(|\omega|)
n_\nu(|\omega|),
& \omega<0.
\end{cases}
\label{eq:appB-two-sided-rate}
\end{equation}
The counting-field-dependent symmetric and antisymmetric combinations are defined as
\begin{subequations}
\label{eq:appB-counted-rates}
\begin{align}
s_{\nu,\chi_\nu}(\omega)
&=
\gamma_\nu(\omega)e^{i\chi_\nu\omega}
+
\gamma_\nu(-\omega)e^{-i\chi_\nu\omega},
\label{eq:appB-counted-symmetric-rate}
\\
a_{\nu,\chi_\nu}(\omega)
&=
\gamma_\nu(\omega)e^{i\chi_\nu\omega}
-
\gamma_\nu(-\omega)e^{-i\chi_\nu\omega}.
\label{eq:appB-counted-antisymmetric-rate}
\end{align}
\end{subequations}
At zero counting field,
\begin{equation}
s_\nu(\omega)\equiv s_{\nu,0}(\omega),
\qquad
a_\nu(\omega)\equiv a_{\nu,0}(\omega),
\label{eq:appB-zero-field-rate-definitions}
\end{equation}
which, for $\omega>0$, reduce to
\begin{equation}
s_\nu(\omega)
=
2\pi\mathcal J_\nu(\omega)
\coth\!\left(\frac{\omega}{2T_\nu}\right),
\qquad
a_\nu(\omega)
=
2\pi\mathcal J_\nu(\omega).
\label{eq:appB-zero-field-rates}
\end{equation}
Accordingly,
\begin{equation}
s_\nu(-\omega)=s_\nu(\omega),
\qquad
a_\nu(-\omega)=-a_\nu(\omega).
\label{eq:appB-rate-parity}
\end{equation}

For the left-bath Floquet--Bohr frequencies
$\omega_j$ ($j=1,2,3$), we use the shorthand
\begin{equation}
\begin{aligned}
s_j&\equiv s_L(\omega_j),
&
a_j&\equiv a_L(\omega_j),
\\
s_j^\chi&\equiv s_{L,\chi_L}(\omega_j),
&
a_j^\chi&\equiv a_{L,\chi_L}(\omega_j).
\end{aligned}
\label{eq:appB-left-rate-shorthand}
\end{equation}
For the right bath at the Floquet quasienergy splitting $\Omega_r$, we similarly define
\begin{equation}
\begin{aligned}
\bar s_R&\equiv s_R(\Omega_r),
&
\bar a_R&\equiv a_R(\Omega_r),
\\
\bar s_R^\chi&\equiv s_{R,\chi_R}(\Omega_r),
&
\bar a_R^\chi&\equiv a_{R,\chi_R}(\Omega_r).
\end{aligned}
\label{eq:appB-right-rate-shorthand}
\end{equation}

All Floquet--Bohr frequencies are retained with their signs. In particular, when
\begin{equation}
\omega_2=\omega_d-\Omega_r<0,
\label{eq:appB-negative-sideband-condition}
\end{equation}
the corresponding rates are evaluated using the negative-frequency branch of Eq.~\eqref{eq:appB-two-sided-rate}.
For later convenience, we define the zero-frequency symmetric rate of the right bath as
\begin{equation}
d_R
\equiv
s_R(0)
=
2\pi
\lim_{\omega\to0^+}
\mathcal J_R(\omega)
\coth\!\left(\frac{\omega}{2T_R}\right).
\label{eq:appB-zero-frequency-noise}
\end{equation}
For the Ohmic spectrum considered in the main text, $d_R=4\pi\alpha_R T_R$.
The transformed Liouvillian is decomposed as
\begin{equation}
\hat{\mathcal L}'(\boldsymbol{\chi})
=
\hat{\mathcal L}'_S
+
\hat{\mathcal L}'_L(\chi_L)
+
\hat{\mathcal L}'_R(\chi_R).
\label{eq:liouvillian-decomposition}
\end{equation}
The coherent contribution is
\begin{equation}
\hat{\mathcal L}'_S
=
\begin{pmatrix}
0 & 0 & 0 & 0 \\
0 & 0 & i\Omega_r & 0 \\
0 & i\Omega_r & 0 & 0 \\
0 & 0 & 0 & 0
\end{pmatrix}.
\label{eq:system-liouvillian}
\end{equation}

For the left bath,
\begin{align}
\ell_{11}^L
={}&
W_1^2(s_1^\chi-s_1)
-\frac{W_2^2}{2}(s_2^\chi+s_2)
\nonumber\\
&-
\frac{W_3^2}{2}(s_3^\chi+s_3),
\\[1mm]
\ell_{13}^L
={}&
\frac{W_1}{2}
\Big[
(W_2+W_3)(s_1^\chi+s_1)
\nonumber\\
&\qquad
+W_2(s_2^\chi-s_2)
+W_3(s_3^\chi-s_3)
\Big],
\\[1mm]
\ell_{14}^L
={}&
\frac{1}{2}
\Big[
W_2^2(a_2^\chi+a_2)
\nonumber\\
&\qquad
-W_3^2(a_3^\chi+a_3)
\Big],
\\[1mm]
\ell_{22}^L
={}&
-W_1^2(s_1^\chi+s_1)
-\frac{W_2^2}{2}s_2
\nonumber\\
&-
\frac{W_3^2}{2}s_3
-\frac{W_2W_3}{2}
(s_2^\chi+s_3^\chi),
\\[1mm]
\ell_{31}^L
={}&
\frac{W_1}{2}
\Big[
(W_2+W_3)(s_1^\chi-s_1)
\nonumber\\
&\qquad
+W_2(s_2^\chi+s_2)
+W_3(s_3^\chi+s_3)
\Big],
\\[1mm]
\ell_{33}^L
={}&
-W_1^2(s_1^\chi+s_1)
-\frac{W_2^2}{2}s_2
\nonumber\\
&-
\frac{W_3^2}{2}s_3
+\frac{W_2W_3}{2}
(s_2^\chi+s_3^\chi),
\\[1mm]
\ell_{34}^L
={}&
\frac{W_1}{2}
\Big[
(W_2-W_3)(a_1^\chi+a_1)
\nonumber\\
&\qquad
+W_2(a_2^\chi+a_2)
-W_3(a_3^\chi+a_3)
\Big],
\\[1mm]
\ell_{41}^L
={}&
\frac{1}{2}
\Big[
W_2^2(a_2-a_2^\chi)
\nonumber\\
&\qquad
+W_3^2(a_3^\chi-a_3)
\Big],
\\[1mm]
\ell_{43}^L
={}&
\frac{W_1}{2}
\Big[
(W_2-W_3)(a_1^\chi-a_1)
\nonumber\\
&\qquad
+W_2(a_2^\chi-a_2)
-W_3(a_3^\chi-a_3)
\Big],
\\[1mm]
\ell_{44}^L
={}&
W_1^2(s_1^\chi-s_1)
+\frac{W_2^2}{2}(s_2^\chi-s_2)
\nonumber\\
&+
\frac{W_3^2}{2}(s_3^\chi-s_3).
\label{eq:left-liouvillian-elements}
\end{align}
The corresponding Floquet weights are
\begin{equation}
\begin{aligned}
W_1&=\frac{\widetilde A}{2\Omega_r},
&
W_2&=\frac{\widetilde\Delta-\Omega_r}{2\Omega_r},
\\
W_3&=\frac{\widetilde\Delta+\Omega_r}{2\Omega_r}.
\end{aligned}
\label{eq:left-floquet-weights}
\end{equation}

For the right bath, the system coupling operator is
\begin{equation}
S_R=C_z\tau_z+C_x\tau_x,
\end{equation}
which gives a finite-frequency channel at $\Omega_r$ and a zero-frequency symmetric contribution
\begin{equation}
d_R\equiv s_R(0).
\end{equation}
Since the latter carries zero energy, it is independent of the counting field $\chi_R$.
The corresponding Liouvillian is
\begin{equation}
\hat{\mathcal L}'_R(\chi_R)
=
\begin{pmatrix}
\ell_{11}^R & 0 & \ell_{13}^R & \ell_{14}^R\\
0 & \ell_{22}^R & 0 & 0\\
\ell_{31}^R & 0 & \ell_{33}^R & \ell_{34}^R\\
\ell_{41}^R & 0 & \ell_{43}^R & \ell_{44}^R
\end{pmatrix},
\label{eq:right-liouvillian}
\end{equation}
with
\begin{align}
\ell_{11}^R
={}&
-\frac{C_x^2}{2}
\left(
\bar s_R^\chi+\bar s_R
\right),
\\
\ell_{13}^R
={}&
C_xC_z
\left(
d_R
+\frac{\bar s_R^\chi-\bar s_R}{2}
\right),
\\
\ell_{14}^R
={}&
-\frac{C_x^2}{2}
\left(
\bar a_R^\chi+\bar a_R
\right),
\\
\ell_{22}^R
={}&
-C_z^2d_R
-\frac{C_x^2}{2}
\left(
\bar s_R^\chi+\bar s_R
\right),
\\
\ell_{31}^R
={}&
\frac{C_xC_z}{2}
\left(
\bar s_R^\chi+\bar s_R
\right),
\\
\ell_{33}^R
={}&
-C_z^2d_R
+\frac{C_x^2}{2}
\left(
\bar s_R^\chi-\bar s_R
\right),
\\
\ell_{34}^R
={}&
\frac{C_xC_z}{2}
\left(
\bar a_R^\chi+\bar a_R
\right),
\\
\ell_{41}^R
={}&
\frac{C_x^2}{2}
\left(
\bar a_R^\chi-\bar a_R
\right),
\\
\ell_{43}^R
={}&
-\frac{C_xC_z}{2}
\left(
\bar a_R^\chi-\bar a_R
\right),
\\
\ell_{44}^R
={}&
\frac{C_x^2}{2}
\left(
\bar s_R^\chi-\bar s_R
\right).
\label{eq:right-liouvillian-elements}
\end{align}

\section{Nonsecular and Secular Steady States at Zero Counting Field}
\label{app:steady-state}

At zero counting field, $\boldsymbol{\chi}=\boldsymbol{0}$, the coherent contribution is given by Eq.~\eqref{eq:system-liouvillian}, while the left-bath Liouvillian reduces to
\begin{equation}
\hat{\mathcal L}'_{L}(0)
=
\begin{pmatrix}
L_{11}^{L}&0&L_{13}^{L}&L_{14}^{L}\\
0&L_{22}^{L}&0&0\\
L_{31}^{L}&0&L_{33}^{L}&L_{34}^{L}\\
0&0&0&0
\end{pmatrix},
\label{eq:appC-LL-matrix}
\end{equation}
with
\begin{align}
L_{11}^{L}
={}&
-W_2^2s_2-W_3^2s_3,
\\
L_{13}^{L}
={}&
W_1(W_2+W_3)s_1,
\\
L_{14}^{L}
={}&
W_2^2a_2-W_3^2a_3,
\\
L_{22}^{L}
={}&
-2W_1^2s_1
-\frac{W_2^2}{2}s_2
-\frac{W_3^2}{2}s_3
\nonumber\\
&-
\frac{W_2W_3}{2}(s_2+s_3),
\\
L_{31}^{L}
={}&
W_1W_2s_2+W_1W_3s_3,
\\
L_{33}^{L}
={}&
-2W_1^2s_1
-\frac{W_2^2}{2}s_2
-\frac{W_3^2}{2}s_3
\nonumber\\
&+
\frac{W_2W_3}{2}(s_2+s_3),
\\
L_{34}^{L}
={}&
W_1(W_2-W_3)a_1
+W_1W_2a_2
-W_1W_3a_3.
\label{eq:appC-left-elements}
\end{align}

At zero counting field, the right-bath contribution is
\begin{equation}
\hat{\mathcal L}'_{R}(0)
=
\begin{pmatrix}
-C_x^2\bar{s}_R
&0
&C_xC_z d_R
&-C_x^2\bar{a}_R
\\
0
&-C_x^2\bar{s}_R-C_z^2d_R
&0
&0
\\
C_xC_z\bar{s}_R
&0
&-C_z^2d_R
&C_xC_z\bar{a}_R
\\
0&0&0&0
\end{pmatrix}.
\label{eq:appC-LR-matrix}
\end{equation}
The terms proportional to $C_z^2d_R$ contribute to coherence damping, whereas $C_xC_zd_R$ couples the population and coherence sectors.

Combining the coherent and bath contributions gives the nonsecular Liouvillian
\begin{equation}
\hat{\mathcal L}'(0)
=
\begin{pmatrix}
L_{11}&0&L_{13}&L_{14}\\
0&L_{22}&i\Omega_r&0\\
L_{31}&i\Omega_r&L_{33}&L_{34}\\
0&0&0&0
\end{pmatrix},
\label{eq:appC-full-NS-generator}
\end{equation}
where $L_{ij}$ denotes the corresponding sum of the left- and right-bath contributions.

The normalized nonsecular steady state satisfies
\begin{equation}
\hat{\mathcal L}'(0)
\left|\rho_{S,\mathrm{ss}}^{\prime,\mathrm{NS}}\right\rangle\rangle
=
0,
\label{eq:appC-NS-stationary-equation}
\end{equation}
with
\begin{equation}
\left|\rho_{S,\mathrm{ss}}^{\prime,\mathrm{NS}}\right\rangle\rangle
=
\begin{pmatrix}
z_{\mathrm{ss}}^{\mathrm{NS}}&
q_{\mathrm{ss}}^{\mathrm{NS}}&
x_{\mathrm{ss}}^{\mathrm{NS}}&
1
\end{pmatrix}^{T}.
\label{eq:appC-NS-stationary-vector}
\end{equation}
Defining
\begin{equation}
\mathcal D_{\mathrm{NS}}
=
L_{11}L_{22}L_{33}
+
L_{11}\Omega_r^2
-
L_{22}L_{13}L_{31},
\label{eq:appC-steady-denominator}
\end{equation}
the stationary components are
\begin{align}
z_{\mathrm{ss}}^{\mathrm{NS}}
={}&
\frac{
L_{22}L_{13}L_{34}
-
L_{14}
\left(
L_{22}L_{33}
+
\Omega_r^2
\right)
}{
\mathcal D_{\mathrm{NS}}
},
\label{eq:appC-zNS}
\\
q_{\mathrm{ss}}^{\mathrm{NS}}
={}&
\frac{
i\Omega_r
\left(
L_{11}L_{34}
-
L_{31}L_{14}
\right)
}{
\mathcal D_{\mathrm{NS}}
},
\label{eq:appC-qNS}
\\
x_{\mathrm{ss}}^{\mathrm{NS}}
={}&
\frac{
L_{22}
\left(
L_{31}L_{14}
-
L_{11}L_{34}
\right)
}{
\mathcal D_{\mathrm{NS}}
}.
\label{eq:appC-xNS}
\end{align}
Thus, the zero-frequency rate $d_R$ affects the nonsecular steady state through the coefficients entering the population--coherence-coupled Liouvillian.
For comparison, the secular generator is obtained by removing all couplings between unequal Floquet--Bohr frequencies at the frequency-resolved level before solving for the steady state. This eliminates the left-bath interference terms proportional to $W_iW_j$ $(i\neq j)$ and the right-bath population--coherence terms proportional to $C_xC_z$.

At zero counting field, the secular Liouvillian reads
\begin{equation}
\hat{\mathcal L}'_{\mathrm{sec}}(0)
=
\begin{pmatrix}
L_{11}&0&0&L_{14}\\
0&-\Gamma_2&i\Omega_r&0\\
0&i\Omega_r&-\Gamma_2&0\\
0&0&0&0
\end{pmatrix},
\label{eq:appC-secular-generator}
\end{equation}
where
\begin{align}
\Gamma_2
={}&
2W_1^2s_1
+\frac{W_2^2}{2}s_2
+\frac{W_3^2}{2}s_3
\nonumber\\
&+
\frac{C_x^2}{2}\bar{s}_R
+
C_z^2d_R
\label{eq:appC-secular-dephasing-rate}
\end{align}
is the coherence-decay rate.

The normalized secular steady state is
\begin{equation}
\left|\rho_{S,\mathrm{ss}}^{\prime,\mathrm{sec}}\right\rangle\rangle
=
\begin{pmatrix}
z_{\mathrm{ss}}^{\mathrm{sec}}&
0&
0&
1
\end{pmatrix}^{T},
\label{eq:appC-secular-stationary-vector}
\end{equation}
with
\begin{equation}
z_{\mathrm{ss}}^{\mathrm{sec}}
=
-\frac{L_{14}}{L_{11}}
=
\frac{
W_2^2a_2
-
W_3^2a_3
-
C_x^2\bar a_R
}{
W_2^2s_2
+
W_3^2s_3
+
C_x^2\bar s_R
}.
\label{eq:appC-secular-steady-state}
\end{equation}
The zero-frequency rate $d_R$ enters only through $\Gamma_2$ and therefore does not affect the secular stationary population imbalance.

The secular steady state is obtained by applying the secular approximation at the frequency-resolved generator level before solving the stationary equations. In general,
\begin{equation}
\left.
\left|\rho_{S,\mathrm{ss}}^{\prime,\mathrm{NS}}\right\rangle\rangle
\right|_{
q_{\mathrm{ss}}^{\mathrm{NS}}
=
x_{\mathrm{ss}}^{\mathrm{NS}}
=
0
}
\neq
\left|\rho_{S,\mathrm{ss}}^{\prime,\mathrm{sec}}\right\rangle\rangle .
\end{equation}

\section{Steady-State Energy Currents}
\label{app:steady-current}

The moment-generating function is obtained from the fourth component of the transformed density vector,
\begin{equation}
\mathcal Z_{\boldsymbol{\chi}}(t)
=
\boldsymbol e_4^{T}
e^{\hat{\mathcal L}'(\boldsymbol{\chi})t}
|\rho_S'(\boldsymbol{\chi},0)\rangle\rangle,
\qquad
\boldsymbol e_4^{T}=(0,0,0,1),
\label{eq:appC-generating-function}
\end{equation}
and the scaled cumulant-generating function is
\begin{equation}
\mathcal F(\boldsymbol{\chi})
=
\lim_{t\to\infty}
\frac{1}{t}
\ln \mathcal Z_{\boldsymbol{\chi}}(t)
=
\lambda_0(\boldsymbol{\chi}),
\label{eq:appC-CGF}
\end{equation}
where $\lambda_0(\boldsymbol{\chi})$ is the Liouvillian eigenvalue continuously connected to zero at $\boldsymbol{\chi}=0$.

The stationary energy current into bath $\nu$ is therefore
\begin{equation}
J_\nu
=
\left.
\frac{\partial\lambda_0(\boldsymbol{\chi})}
{\partial(i\chi_\nu)}
\right|_{\boldsymbol{\chi}=0}.
\label{eq:appC-current-from-CGF}
\end{equation}
Defining
\begin{equation}
\hat{\mathcal J}'_\nu
=
\left.
\frac{\partial\hat{\mathcal L}'(\boldsymbol{\chi})}
{\partial(i\chi_\nu)}
\right|_{\boldsymbol{\chi}=0},
\label{eq:appC-current-superoperator}
\end{equation}
the non-Hermitian Feynman--Hellmann relation gives
\begin{equation}
J_\nu^{\rm NS}
=
\boldsymbol e_4^{T}
\hat{\mathcal J}'_\nu
|\rho_{S,\mathrm{ss}}^{\prime,\mathrm{NS}}\rangle\rangle .
\label{eq:appC-FH-current}
\end{equation}

For compactness, we introduce the energy-weighted rates
\begin{equation}
\mathcal S_\nu(\omega)
=
\frac{\omega}{2}s_\nu(\omega),
\qquad
\mathcal A_\nu(\omega)
=
\frac{\omega}{2}a_\nu(\omega).
\label{eq:appC-energy-weighted-rates}
\end{equation}
Since $s_\nu(\omega)$ is even and $a_\nu(\omega)$ is odd,
$\mathcal S_\nu(\omega)$ is odd whereas
$\mathcal A_\nu(\omega)$ is even, so these definitions apply directly to signed Floquet--Bohr frequencies.

Only the fourth row of $\hat{\mathcal J}'_\nu$ contributes to the stationary current,
\begin{equation}
\boldsymbol e_4^T
\hat{\mathcal J}'_\nu
=
\begin{pmatrix}
K_{\nu,z} & 0 & K_{\nu,x} & Q_\nu
\end{pmatrix}.
\label{eq:appC-current-row}
\end{equation}
For the left bath,
\begin{subequations}
\label{eq:appC-left-current-kernels}
\begin{align}
K_{L,z}
={}&
-W_2^2\mathcal S_L(\omega_2)
+
W_3^2\mathcal S_L(\omega_3),
\\
K_{L,x}
={}&
W_1(W_2-W_3)\mathcal S_L(\omega_1)
\nonumber\\
&+
W_1W_2\mathcal S_L(\omega_2)
-
W_1W_3\mathcal S_L(\omega_3),
\\
Q_L
={}&
2W_1^2\mathcal A_L(\omega_1)
+
W_2^2\mathcal A_L(\omega_2)
\nonumber\\
&+
W_3^2\mathcal A_L(\omega_3).
\end{align}
\end{subequations}
For the right bath,
\begin{equation}
\begin{aligned}
K_{R,z}
&=
C_x^2\mathcal S_R(\Omega_r),
\\
K_{R,x}
&=
-C_xC_z\mathcal S_R(\Omega_r),
\\
Q_R
&=
C_x^2\mathcal A_R(\Omega_r).
\end{aligned}
\label{eq:appC-right-current-kernels}
\end{equation}
The zero-frequency rate $d_R$ does not enter these kernels because it carries no exchanged energy; its influence on $J_\nu^{\rm NS}$ arises only through the stationary state.

Substituting the nonsecular steady state gives
\begin{equation}
J_\nu^{\rm NS}
=
K_{\nu,z}z_{\mathrm{ss}}^{\rm NS}
+
K_{\nu,x}x_{\mathrm{ss}}^{\rm NS}
+
Q_\nu .
\label{eq:appD-nonsecular-current}
\end{equation}
The term proportional to $x_{\mathrm{ss}}^{\rm NS}$ represents the explicit coherence contribution, while coherence also affects the current indirectly through its feedback on $z_{\mathrm{ss}}^{\rm NS}$.

For the secular dynamics, the cross-frequency kernel $K_{\nu,x}$ is absent, yielding
\begin{equation}
J_\nu^{\rm sec}
=
K_{\nu,z}z_{\mathrm{ss}}^{\rm sec}
+
Q_\nu .
\label{eq:appD-secular-current-general}
\end{equation}
Explicitly,
\begin{align}
J_L^{\rm sec}
={}&
\left[
-W_2^2\mathcal S_L(\omega_2)
+
W_3^2\mathcal S_L(\omega_3)
\right]
z_{\mathrm{ss}}^{\rm sec}
\nonumber\\
&+
2W_1^2\mathcal A_L(\omega_1)
+
W_2^2\mathcal A_L(\omega_2)
+
W_3^2\mathcal A_L(\omega_3),
\label{eq:appD-left-secular-current}
\\
J_R^{\rm sec}
={}&
C_x^2
\left[
\mathcal S_R(\Omega_r)
z_{\mathrm{ss}}^{\rm sec}
+
\mathcal A_R(\Omega_r)
\right].
\label{eq:appD-right-secular-current}
\end{align}

The nonsecular correction can be written as
\begin{equation}
\Delta J_\nu^{\rm NS-sec}
\equiv
J_\nu^{\rm NS}-J_\nu^{\rm sec}
=
K_{\nu,x}x_{\mathrm{ss}}^{\rm NS}
+
K_{\nu,z}
\left(
z_{\mathrm{ss}}^{\rm NS}
-
z_{\mathrm{ss}}^{\rm sec}
\right).
\label{eq:appD-nonsecular-correction}
\end{equation}
Using the first stationary equation,
\begin{equation}
z_{\mathrm{ss}}^{\rm NS}
-
z_{\mathrm{ss}}^{\rm sec}
=
-\frac{L_{13}}{L_{11}}
x_{\mathrm{ss}}^{\rm NS},
\label{eq:appD-feedback-identity}
\end{equation}
we obtain
\begin{equation}
\Delta J_\nu^{\rm NS-sec}
=
\left(
K_{\nu,x}
-
K_{\nu,z}
\frac{L_{13}}{L_{11}}
\right)
x_{\mathrm{ss}}^{\rm NS}.
\label{eq:appD-closed-correction}
\end{equation}
The two terms represent, respectively, the direct coherence contribution and the indirect population feedback induced by the nonsecular coupling.

\end{document}